# Maraging of LPBF Ti-6242S investigated by tensile testing and correlative atom probe tomography and transmission electron microscopy

Joonhwan Kim [a,*], Shenglu Lu [b], Yoonhee Lee[c], Milan Brandt [b], Ma Qian [b], Peter D. Hodgson [a], Ross K.W. Marceau [a,*]

[a] Institute for Frontier Materials, Deakin University, Geelong Waurn Ponds, VIC 3216, Australia

[b] Centre for Additive Manufacturing, School of Engineering, RMIT University, Melbourne, VIC 3000, Australia

[c] Department Microstructure Physics and Alloy Design, Max Planck Institute for Sustainable Materials, Max-Planck-Str. 1, Düsseldorf 40237, Germany

*Corresponding authors: doreija@gmail.com and ross.marceau@gmail.com

## Abstract

Laser powder bed fusion (LPBF) produces Ti-6242S with a hierarchical martensitic ($\alpha'$) microstructure whose response to post-build ageing remains incompletely understood, particularly the interplay between $\beta$ precipitation, solute redistribution and mechanical behaviour. LPBF Ti-6242S was aged at 598 °C for 8 h, here termed maraging, and the microstructure, tensile properties and local chemistry were characterised using scanning electron microscopy, atom probe tomography (APT) and correlative transmission electron microscopy automated crystal orientation mapping (TEM-ACOM) with APT. The as-built condition exhibited evidence of intrinsic thermal ageing arising from repeated LPBF thermal cycling, with Sn, Zr, Mo and Si segregation at $\alpha'$ lath boundaries and a Mo-enriched $\beta$ embryo adjacent to an $\alpha'$ lath boundary. Maraging produced multimodal $\beta$ precipitation comprising grain-boundary, lath-junction and high-aspect-ratio oblate ellipsoidal intragranular $\beta$ precipitates that formed local parallel arrays within $\alpha$ laths. Tensile testing and Kocks–Mecking analysis showed that the aged condition exhibited only a slight increase in yield strength together with reduced ultimate tensile strength because strengthening from $\beta$ precipitation was counterbalanced by reductions in $\alpha'$ lath-boundary density, dislocation density and solid-solution strengthening caused by solute redistribution. Correlative TEM-ACOM and APT further showed that the predominant 63.26° $\alpha/\alpha$ grain boundary is geometrically unfavourable for basal and prismatic $\langle a \rangle$ slip transfer, while grain boundaries with identical misorientation exhibited different element-resolved segregation behaviour, indicating that misorientation alone does not determine grain-boundary chemistry. These results provide a mechanistic description of how intrinsic thermal history and subsequent maraging collectively govern the microstructural evolution and tensile response of LPBF Ti-6242S.

# 1. Introduction

Materials with high specific strength, creep resistance and microstructural stability at elevated temperatures are required for aerospace and high-performance automotive engineering. Titanium alloys occupy a central position among these materials [1-3]. Near-α titanium alloys such as Ti-6Al-2Sn-4Zr-2Mo-0.1Si (Ti-6242S) are used for elevated temperature applications because they exhibit excellent mechanical strength and stability up to approximately 550 °C [1, 4]. However, their wider structural application has been restricted by high refining and machining costs relative to steel and aluminium [5]. The economic barrier is particularly severe in the aerospace industry, where conventionally machined Ti alloy components often contain only about 5 to 10% of the purchased Ti in the finished part [6].

Metal additive manufacturing (AM), particularly laser powder bed fusion (LPBF), can reduce material loss by near-net shape fabrication with minimal material waste [7, 8]. The exceptionally high cooling rates of LPBF ($10^4$–$10^6$ K $s^{-1}$) generate microstructures far from equilibrium due to rapid solidification and steep thermal gradients [9-11]. In titanium alloys, rapid solidification promotes the formation of an ultrafine martensite ($\alpha'$) that provides microstructural refinement and high strength [12, 13]. LPBF-fabricated Ti-6242S has been reported to reach an ultimate tensile stress (UTS) of approximately 1.38 GPa and a yield strength (YS) of approximately 1.29 GPa [14], which is well above the typical cast value of about 0.9 GPa [15]. The superior as-built strength arises from the high density of $\alpha'$ lath boundaries and tangled dislocations generated by the rapid solidification and repeated thermal cycles of LPBF, which act as strong barriers to dislocation motion [16-18].

The as-built martensitic microstructure produced by LPBF is thermally unstable and requires stabilisation before elevated-temperature service [17, 19]. For conventional Ti-6242, an aging treatment at 595 °C for 8 h has been used for this purpose [15]. This heat treatment partially decomposes the hierarchical martensitic microstructure into α laths and nanoscale β precipitates while retaining the original acicular morphology [14, 20]. The changes in tensile properties have mainly been explained as resulting from nanoscale β precipitates [14, 21]. The combination of a martensitic starting microstructure and subsequent precipitation strengthening is conceptually analogous to maraging steels [22]. However, the adaptation and understanding of precipitation-strengthening design to titanium remains incomplete, particularly with respect to the systematic characterisation of β precipitates in LPBF Ti-6242S.

β precipitation in post heat-treated LPBF Ti-6242S has been reported both at α/α boundaries and within α grains [3, 19]. However, the morphology, spatial distribution and local chemistry of the very fine intragranular β precipitates remain insufficiently characterised. In addition, α′ lath decomposition accompanied by β precipitation and martensitic recovery occur during standard ageing. The respective contributions of these microstructural changes to the differences in tensile properties and work-hardening behaviour between the as-built and aged conditions have received little attention. The very fine α′ grains within the hierarchical martensitic structure make misorientation analysis using conventional electron backscattered diffraction (EBSD) difficult. This challenge highlights the need for atom probe tomography (APT) and automated crystal orientation mapping (ACOM) using transmission electron microscopy (TEM). APT provides three-dimensional compositional information with near-atomic spatial resolution and enables local solute segregation to be quantified, and ACOM provides crystallographic orientation maps of very fine α grains and determines misorientations between them. Together, correlative TEM-ACOM and APT link the crystallographic characteristics of individual α/α grain boundaries with their local chemistry.

In the present study, the effects of a maraging treatment at 598 °C for 8 h on the microstructure and tensile properties of LPBF Ti-6242S were investigated. A direct correlative microscopy approach using TEM-ACOM and APT on the same specimens was applied to examine α/α grain boundary (GB) crystallography and solute segregation. The morphology, spatial distribution and composition of β precipitates, particularly intragranular β precipitates formed within α grains, and solute partitioning between the α and β phases were examined using APT analysis. The microstructural factors responsible for the differences in tensile properties between the as-built and aged conditions were investigated, and the work-hardening behaviour of the two conditions was evaluated using Kocks–Mecking analysis. The crystallographic orientations of very fine $\alpha$ grains and the misorientations across $\alpha/\alpha$ GBs were determined from the ACOM data, and solute segregation at the corresponding boundaries was measured by APT. Understanding the effect of maraging, namely martensitic recovery, solute redistribution and $\beta$ precipitation, on tensile behaviour provides a basis for the microstructural design of ultra-high strength LPBF Ti-6242S.

## 2. Methods

Pre-alloyed gas-atomised powder was used for LPBF. Cylindrical tensile specimens (diameter of 4 mm and a gauge length of 16 mm) were fabricated on a ProX300 LPBF system. LPBF processing was carried out in an argon atmosphere, with oxygen kept below approximately 300 ppm. The scan vector was rotated by 90° after each layer. The LPBF parameters were a laser power of 240 W, a scan speed of 1500 mm/s, a hatch spacing of 85 µm and a layer thickness of 40 µm. The process parameters corresponded to a volumetric energy density of approximately 47.1 $J/mm^3$. Aging was performed at 598 °C for 8 hours in an argon atmosphere, followed by furnace cooling. Bulk chemical analysis of the as-built samples confirmed near-nominal alloying levels and low contamination, as listed in Table 1.

**Table 1.** Bulk chemical analysis measured by spark optical emission spectroscopy (spark-OES).

| | Ti | Al | Sn | Zr | Mo | Si | Fe | O | N | Cr |
| --- | --- | --- | --- | --- | --- | --- | --- | --- | --- | --- |
| **Nominal (wt.%)** | Bal. | 6 | 2 | 4 | 2 | 0.1 | - | - | - | - |
| **Spark-OES (wt.%)** | Bal. | 5.60 | 1.80 | 3.35 | 1.71 | 0.08 | 0.12 | 0.11 | 0.014 | 0.01 |
| **Spark-OES (at.%)** | Bal. | 9.82 | 0.72 | 1.74 | 0.84 | 0.14 | 0.10 | 0.33 | 0.047 | 0.009 |

Tensile tests were carried out at a nominal strain rate of $10^{-3}$ $s^{-1}$ using an Instron 5982 testing machine equipped with a video extensometer. Three specimens were tested for both the as-built and aged conditions. Engineering stress–strain curves were converted to true stress–true plastic strain curves before Kocks–Mecking analysis. The instantaneous work-hardening rate $\theta$ was calculated as $d\sigma/d\varepsilon$ from the converted data up to the onset of necking. Derivative noise was reduced with a Savitzky–Golay filter at a strain window of 0.005.

After tensile testing, specimens for microstructural analysis were sectioned from the undeformed grip regions (clamped portion) of the fractured tensile specimen using a Struers Accutom-100 precision cutting machine equipped with a 50A13 silicon carbide (SiC) cut-off wheel. The specimen sections were hot-mounted in conductive PolyFast™ resin using a Struers CitoPress-30 mounting press at 180 °C and 250 bar. Mechanical grinding was performed using SiC papers with a grit sequence of 80, 600, 1200, and 4000. Subsequently, chemical-mechanical polishing was conducted on a Struers Tegramin-25 polisher using colloidal silica ($SiO_2$) suspensions with particle sizes of 9, 6, 3, and 1 µm. The final polishing step was performed using a 0.04 µm silica suspension mixed with a 30% hydrogen peroxide ($H_2O_2$) solution to assist removal of the mechanically deformed surface layer.

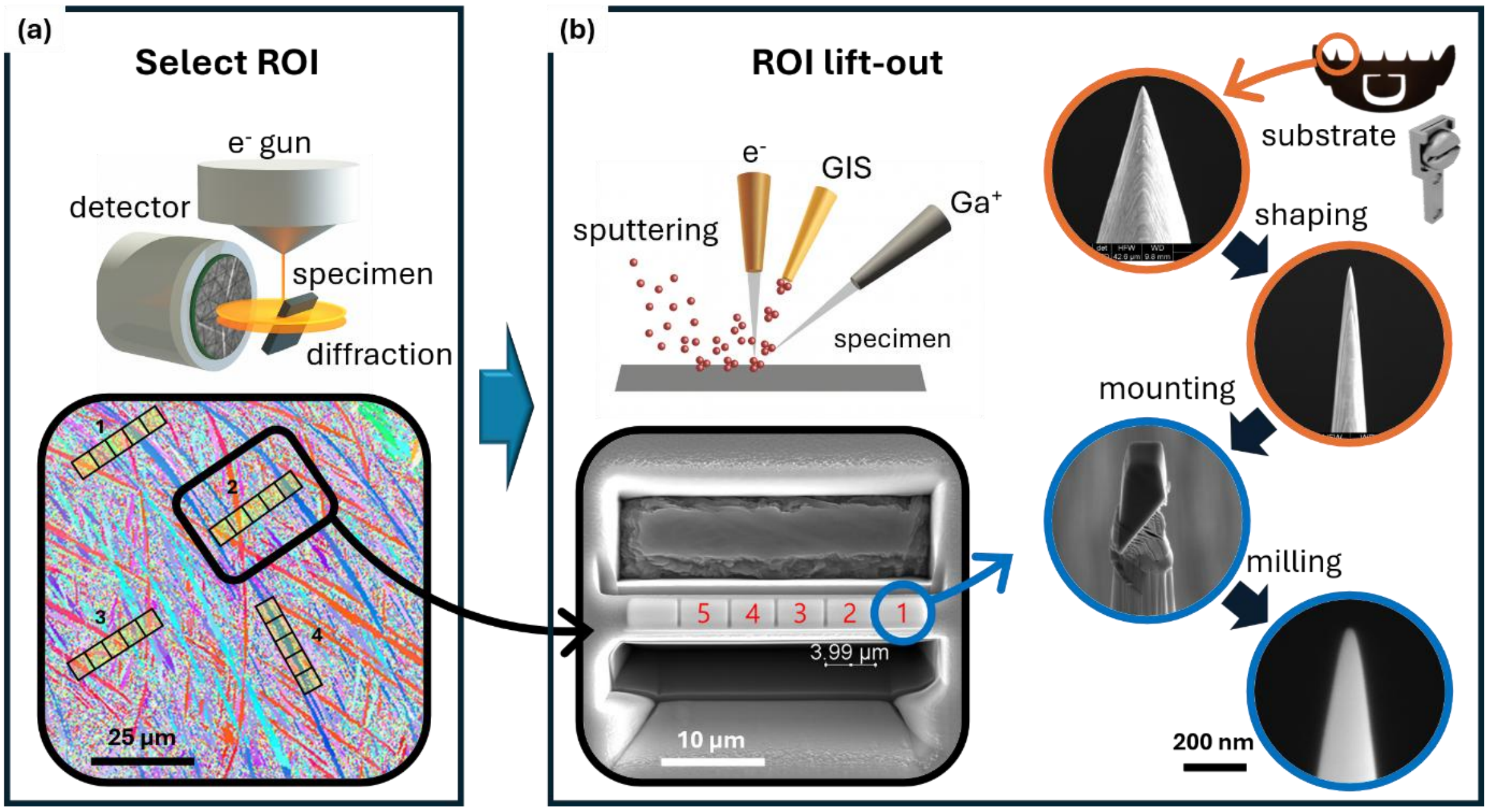

**Fig. 1.** Workflow of the EBSD-guided site-specific focused ion beam (FIB) lift-out for APT specimen preparation. (a) selection of the ROI using EBSD orientation mapping; (b) Extraction of the targeted region of interest (ROI), followed by annular milling to fabricate a needle-shaped APT specimen with tip apex radius < 50 nm. GIS denotes the gas injection system.

EBSD characterisation was carried out on an FEI Quanta 3D focused ion beam scanning electron microscopy (FIB-SEM) instrument, using a step size of 40 nm. As shown in Fig. 1a, orientation mapping was employed to map the microstructure and to select a region of interest (ROI) containing α/α boundary networks. Kernel average misorientation (KAM) maps were calculated from the EBSD data with a third-nearest-neighbour kernel and a maximum allowable misorientation of 5°. The same clean-up procedure was applied to the as-built and aged datasets before KAM analysis.

As illustrated in Fig. 1b, each selected area was divided into five adjacent sub-regions to improve spatial coverage and to allow replicate sampling. Site-specific specimens were prepared from these sub-regions by FIB lift-out and mounted on electropolished PNTY™ grids (Microscopy Supplies Australia), which consist of pre-sharpened tungsten posts. FIB annular milling was then used to form sharp needle specimens (< 50 nm end tip radius) for APT. The sharpening process was conducted at 30 kV by progressively reducing the beam current from 1 nA to 50 pA and the inner milling diameter from 2 µm to 0.1 µm. Finally, a low-energy cleaning step was performed at 5 kV and 16 pA to remove the surface damage layer caused by Ga ion implantation.

TEM analysis was conducted on the APT needle-shaped specimens using a JEOL 2100F operated at 200 kV. Crystallographic information for the individual α grains was acquired by ACOM using the NanoMEGAS ASTAR system. A 5° misorientation threshold was applied to the ACOM orientation maps for α/α boundary identification. To remove hydrocarbon contamination and adsorbates accumulated during consecutive electron-microscopy steps, the specimens were plasma-cleaned using a Fischione Model 1020 plasma cleaner with a gas mixture of 75% Ar and 25% $O_2$ under a vacuum of $10^{-7}$ mbar [23]. APT experiments were performed on a LEAP 5000 XR atom probe (CAMECA Instruments) using a set-point temperature of 50 K, laser pulsing at 50 pJ and a pulse repetition rate of 200 kHz. A total of 7 APT specimens were analysed from the as-built condition and 19 from the aged condition.

Data reconstruction and quantitative analysis were subsequently performed using the CAMECA AP Suite 6.3 software package. β-precipitate features were segmented using a Mo isoconcentration threshold. Threshold sensitivity was assessed by repeating the segmentation at lower and higher Mo thresholds. Aspect ratio and composition were measured only for features retained across the tested threshold range. GB-region composition profiles were extracted from five ROIs of the same size and averaged for plotting.

# 3. Results and discussion

## 3.1 Characteristics of as-built and aged microstructure

The backscattered electron (BSE) image in Fig. 2a for the as-built condition shows a continuous basket-weave network of acicular $\alpha'$ laths across the field of view. The high cooling rates during LPBF caused the high temperature $\beta$ phase to transform into supersaturated $\alpha'$ [13]. Laths of varying width, length and orientation form an interlocking arrangement, with fine, closely spaced sub-laths between broader laths. Locally parallel groups of $\alpha'$ laths are visible within the interlocking network. The magnified view in Fig. 2b shows many fine laths terminating at or impinging on broader laths and reveals a hierarchical martensitic structure. The observed lath terminations and impingements show that $\alpha'$ grows until it encounters barriers such as other plates, which indicates that martensitic growth proceeds by the motion of a transformation interface without long-range solute diffusion [24]. Quartic $\alpha'$ laths have been reported in selective laser melting (SLM) Ti-6Al-4V, but they are difficult to resolve in the present BSE image [16]. Closely spaced parallel bands of alternating contrast are visible within several $\alpha'$ laths and are shown at higher magnification in Fig. 2c. Some of these bands resemble fine twin lamellae reported within $\alpha'$ laths in martensitic Ti alloys [25]. However, fine striations occur in both dislocated laths and internally twinned plates of $\alpha'$ and may be faulted domains formed by the shuffle during the $\beta$-to-$\alpha'$ transformation [26].

After ageing, Fig. 2d retains the basket-weave lath structure inherited from the as-built martensitic structure. The $\alpha'$ appears to have retained its initial acicular morphology during the rejection of solute elements from the supersaturated $\alpha'$ solid solution. The main microstructural change is the appearance of two populations of bright $\beta$ precipitates. Relatively coarse, elongated precipitates occur along $\alpha/\alpha$ lath boundaries as shown in the magnified view in Fig. 2e, and much finer precipitates present within broad $\alpha$ laths are more clearly resolved in Fig. 2f. The bright BSE contrast of the $\beta$ precipitates results from higher Mo content, which increases their mean atomic number and produces a stronger backscattered electron signal than the surrounding $\alpha$ matrix. Boundary precipitation is discontinuous, and not all $\alpha/\alpha$ lath boundaries contain precipitates. Coarser $\beta$ precipitates are occasionally observed at junctions between $\alpha$ laths. The intragranular precipitates are more abundant in some laths than in others and form dense, approximately parallel arrays in several laths. Some arrays of bright precipitates are aligned with the closely spaced intra-lath striations observed in Fig. 2a, which argues against interpreting these striations as twin boundaries. They are low-energy interfaces with highly ordered atomic structures and are unlikely to provide favourable sites for precipitation [27]. BSE imaging reveals the lath arrangement and the distribution of bright precipitates but cannot determine changes in lath composition between the as-built and aged conditions. Nor can it characterise the morphology and composition of individual $\beta$ precipitates or quantify the local chemistry of $\alpha/\alpha$ lath boundaries. Hence, APT was used for three-dimensional microstructural and compositional characterisation.

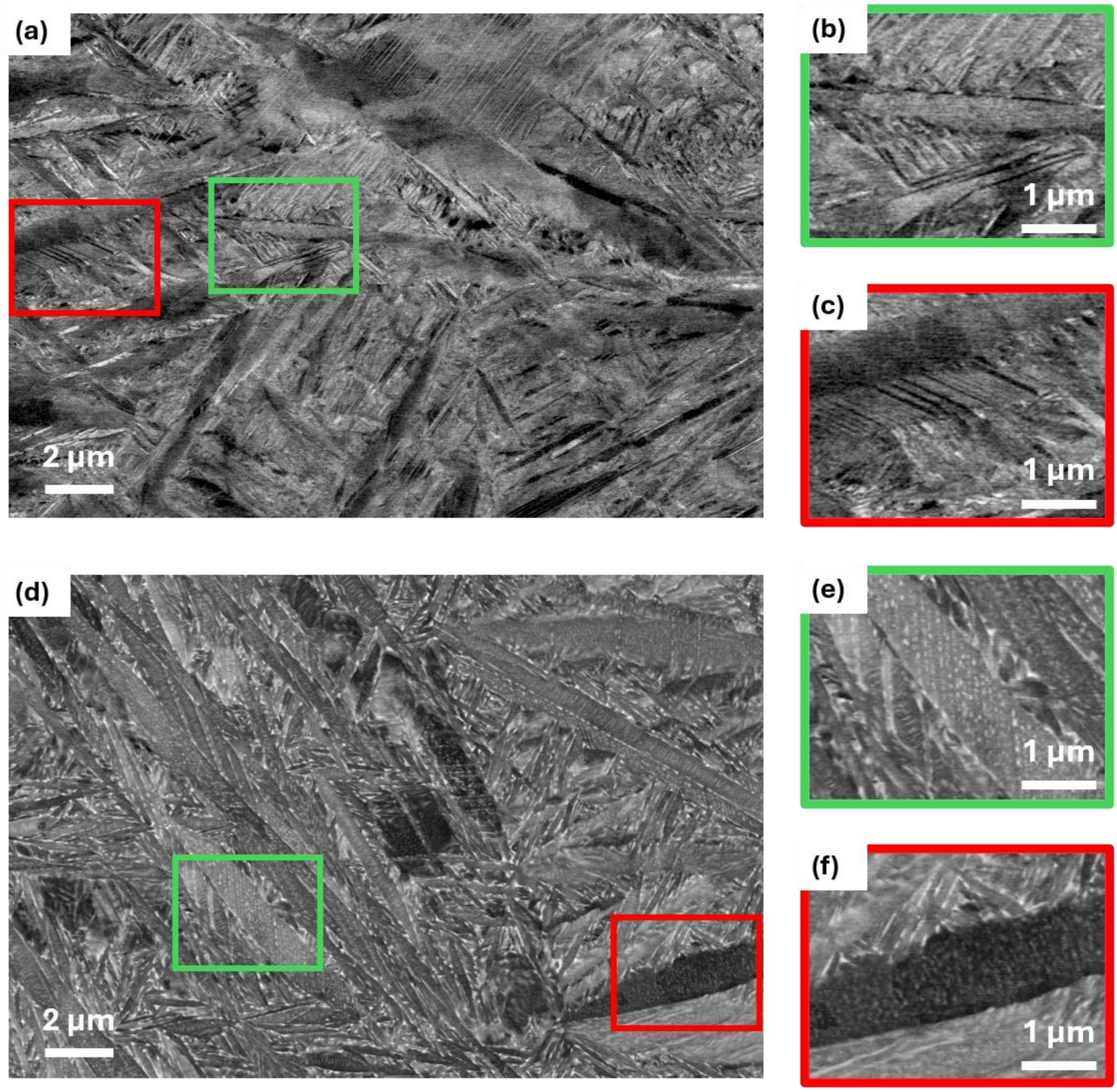

**Fig. 2**. BSE images of LPBF Ti-6242S in the as-built (a–c) and aged (d–f) conditions. The green- and red-boxed regions in (a) are shown at higher magnification in (b) and (c), respectively, and those in (d) are shown at higher magnification in (e) and (f), respectively.

APT analysis of the as-built microstructure shown in Fig. 3a reveals isosurfaces for Sn (1.5

at.%), Zr (3.5 at.%), Si (1 at.%) and Mo (2 at.%). These ‘isosurfaces’ highlight narrow, slightly undulating planar sheets that trace the position of $\alpha'$ lath boundaries. To quantify the boundary composition, a cylindrical sub-volume (30 nm in diameter and 60 nm in length) was extracted normal to the boundary, shown in red in Fig. 3a. The corresponding one-dimensional (1D) composition profile along the length axis of the cylinder is given in Fig. 3c and shows Mo and Zr enrichment up to 2.7 at.% and 3.4 at.% respectively, while Sn and Si show weaker local accumulation up to 1.4 at.% and 1.0 at.% respectively. A solute depletion zone is observed in the vicinity of lath boundaries, where the Mo concentration drops to 0.4 at.%, which is approximately half the average martensite matrix concentration (0.9 at.%) observed within the lath interior. Fig. 3d shows a proximity histogram of a Mo-enriched feature located near the lath boundary from Fig. 3c. The feature reaches a maximum concentration of 5.1 at.% Mo (in contrast to 2.7 at.% Mo in the adjacent lath boundary). This is interpreted as a $\beta$ embryo because its Mo concentration is approximately twice that at the lath boundary but about half that measured in developed $\beta$ precipitates (see Fig. 4b). Solute segregation along the $\alpha'$ lath boundaries and the Mo-enriched $\beta$ embryo appear to result from short-range solute diffusion from the supersaturated $\alpha'$ martensite under the repeated layer-wise thermal cycling inherent to LPBF. This cyclic heat exposure acts as an intrinsic heat treatment and offers a potential route to control solute behaviour, thereby enabling the design of Ti alloys directly in the as-built state without post heat treatment.

Fig. 3b shows solute isosurfaces in the aged condition, where the Mo and Si isosurfaces delineate two $\beta$ precipitates and GBs. In contrast to the as-built state, the Zr and Sn isosurfaces do not show these microstructural features. The 1D composition profile in Fig. 3e, obtained from the blue cylindrical sub-volume (30 nm diameter, 40 nm length) across the $\alpha/\alpha$ GB in Fig. 3b, shows that the Mo and Si concentrations in the $\alpha$ matrix are markedly lower than those in the as-built $\alpha'$ (Fig. 3a). The boundary reaches about 5.5 at.% Zr, 1.8 at.% Mo, and 0.5 at.% Si. To summarise, the APT data show that Mo and Si exhibit relatively strong segregation to the GB compared with their concentrations in the $\alpha$ matrix. Zr also segregates to the GB, but less strongly than Mo and Si, whereas Sn shows no appreciable concentration difference between the GB and the $\alpha$ matrix.

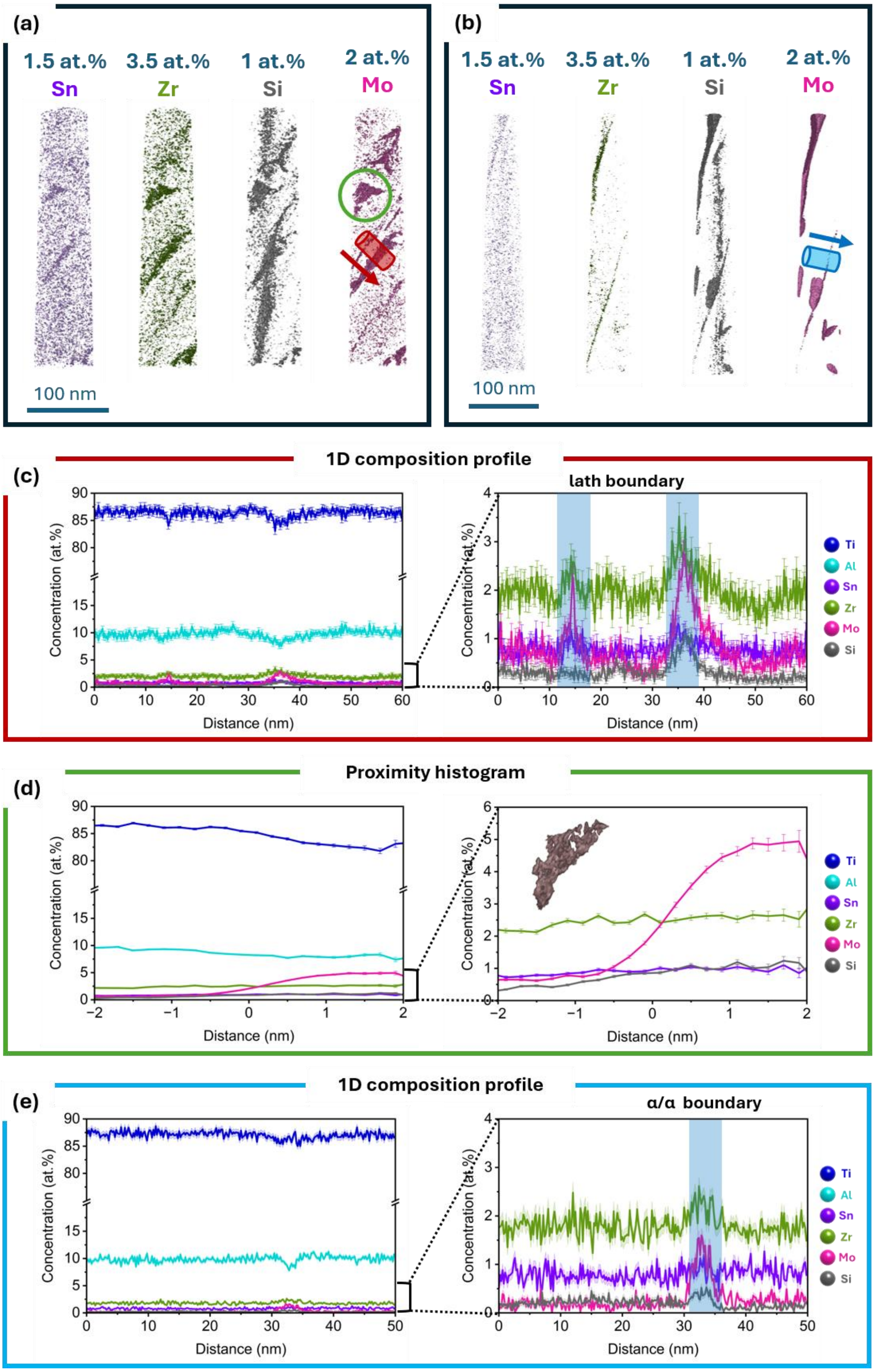

**Fig. 3.** APT maps showing isosurfaces for Sn, Zr, Si and Mo in the (a) as-built and (b) aged conditions. (c) 1D compositional profile taken from the red cylinder shown in (a). (d) Proximity histogram and corresponding isosurface shown in the green circle in (a). (e) 1D compositional profile taken from the blue cylinder shown in (b).

## 3.2 Evolution of β precipitates (aged condition)

### 3.2.1 Grain boundary β precipitates

Fig. 4a shows a β precipitate (labelled “β”) between two α lath boundaries (labelled “GB”). A 6 at.% Mo isosurface is shown together with Mo atoms represented as dots, and the isosurface indicates the β precipitate. Although the small analysis volume of APT does not fully capture the precipitate morphology, the isosurface suggests a lenticular β precipitate. Fig. 4b presents the proximity histogram constructed relative to the Mo isosurface in Fig. 4a, where Mo is about 0.5 at.% in the α matrix with a steep increase at the α/β GB. Zr declines across the β interior with a gradient opposite to that of Mo. Si shows boundary enrichment similar to Mo, with an increase from about 0.2 at.% in the α matrix to nearly 1.7 at.% at the α/β GB. Si remains stable at about 1.5 at.% across the β interior without a concentration gradient. Traversing from α to β the Sn profile remains approximately constant at 0.8 at.%.

Fig. 4c shows one large β precipitate where several GBs intersect. The adjoining GBs provide several closely spaced sites for heterogeneous β nucleation, and nucleus formation at the junction absorbs existing boundary area and lowers the critical energy required for nucleation [28, 29]. The irregular outline and variable thickness suggest that β precipitates nucleated independently at these sites and grew until they impinged and coalesced into a single precipitate extending several hundred nanometres. The 1D composition profile in Fig. 4d was obtained through the centre of the cylindrical sub-volume (blue region of interest shown in Fig. 4c) and shows asymmetric solute gradients within the β precipitate. Mo is about 0.5 at.% in the α matrix, rises sharply at the α/β GB, and displays an interior β concentration profile that spans 10.9 to 12.9 at.%. Zr is close to 2.0 at.% in the matrix, almost 2.9 at.% at the α/β GBs. The Zr concentration declines across the β interior with a gradient opposite to that of Mo. Si shows similar boundary enrichment, with an increase from about 0.2 at.% in the α matrix to nearly 1.9 at.% at the α/β GB. Si remains stable at about 1.5 at.% across the β interior without a concentration gradient. Sn remains essentially constant at about 0.8 at.% from α to β to α.

Growth and merging of neighbouring precipitates can produce local solute redistribution, which is reflected in the gradients observed across the large β precipitate. The strong Si segregation at the α/β GB may result from wetting of the α/α GB as β precipitates spread along it. The β phase replaces the α/α GB with a continuous layer during this growth/merging process, consuming the original boundary [30]. The Si that had resided on the α/α GB may have been displaced outward because the solubility of Si in the β phase is very limited.

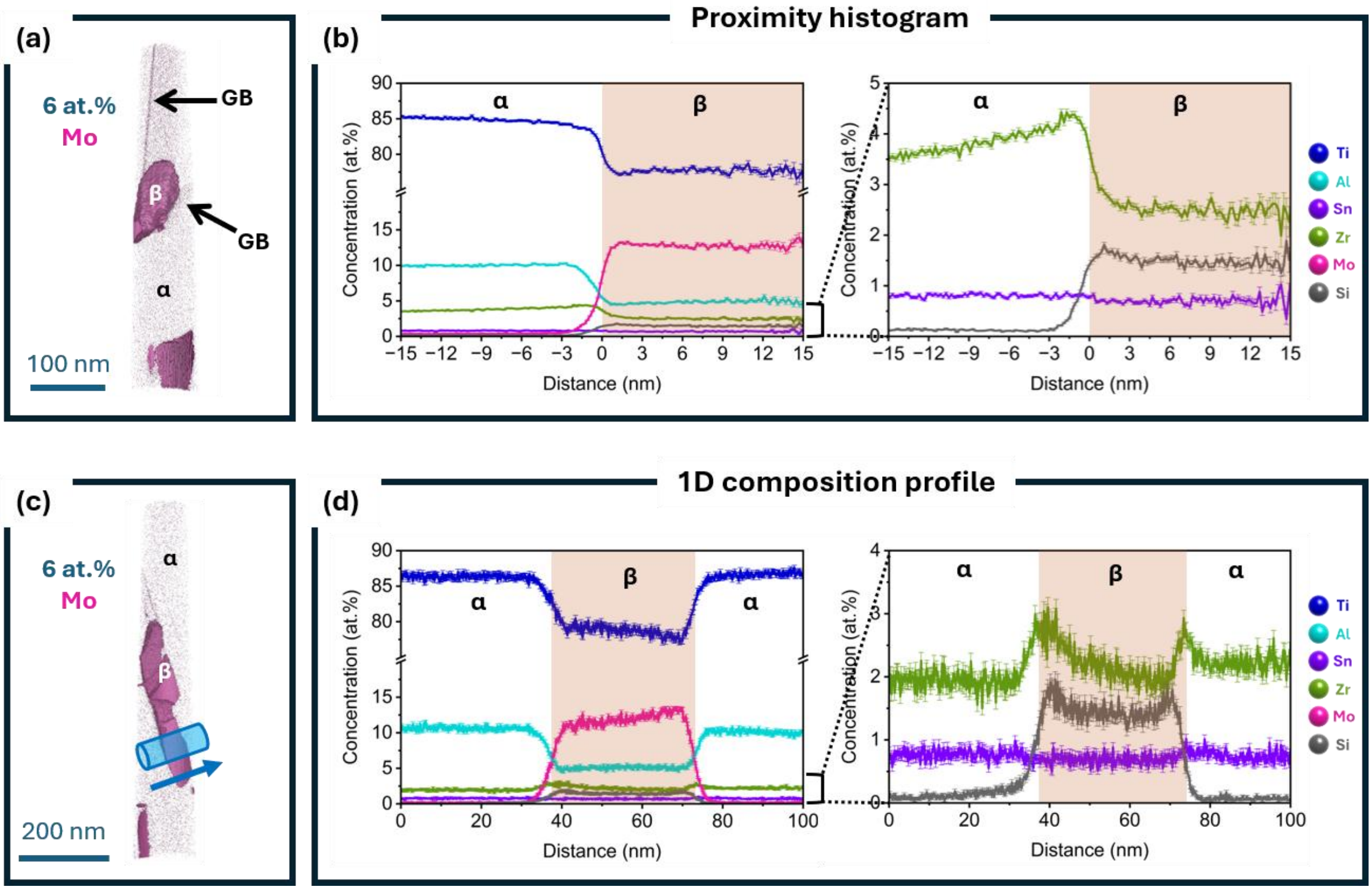

**Fig. 4.** APT analysis of β precipitates in the aged condition. (a) and (c) three-dimensional (3D) maps of Mo including 6 at.% Mo isosurface. (b) Proximity histogram and magnified section from the β precipitate isosurface labelled in (a). (d) 1D compositional profile and magnified section from the blue cylinder shown in (c).

### 3.2.2 Intragranular β precipitation

Fig. 5a shows an APT reconstruction of an aged sample with β precipitates located inside a single α grain and arranged in a parallel array. Within this array the precipitates show the same habit plane orientation and elongation direction. A vertical α/α GB is observed along the side of the analysed volume and a β precipitate is located on the boundary. Fig. 5b shows a proximity histogram from the magnified intragranular β precipitate, showing Mo and Si concentrations similar to those of the β precipitate at the GB in Fig. 4b, but the Zr profile increases from the α matrix towards the β precipitate interior.

The present APT dataset does not directly resolve the crystallographic relationship between the intragranular β precipitates and the α grain, but the pronounced parallel arrangement and similar morphology suggest an underlying crystallographic correspondence. Previous studies have shown that β precipitates that form within α can adopt a close to Burgers orientation relationship (BOR) with the host α matrix [31]. The BOR, $\{0001\}_{\alpha} \parallel \{110\}_{\beta}$, indicates that the broad facets are expected to correspond to low energy semi-coherent α/β interfaces [32]. By contrast, edge segments normal to the broad facets can contain dislocation arrays and step or disconnection defects that accommodate dilatational misfit during thickening and increase the local α/β interfacial energy [33]. Disconnections and ledges can enable broad facet growth, while misfit-dislocation arrays at the rim can impose drag and suppress thickness increase.

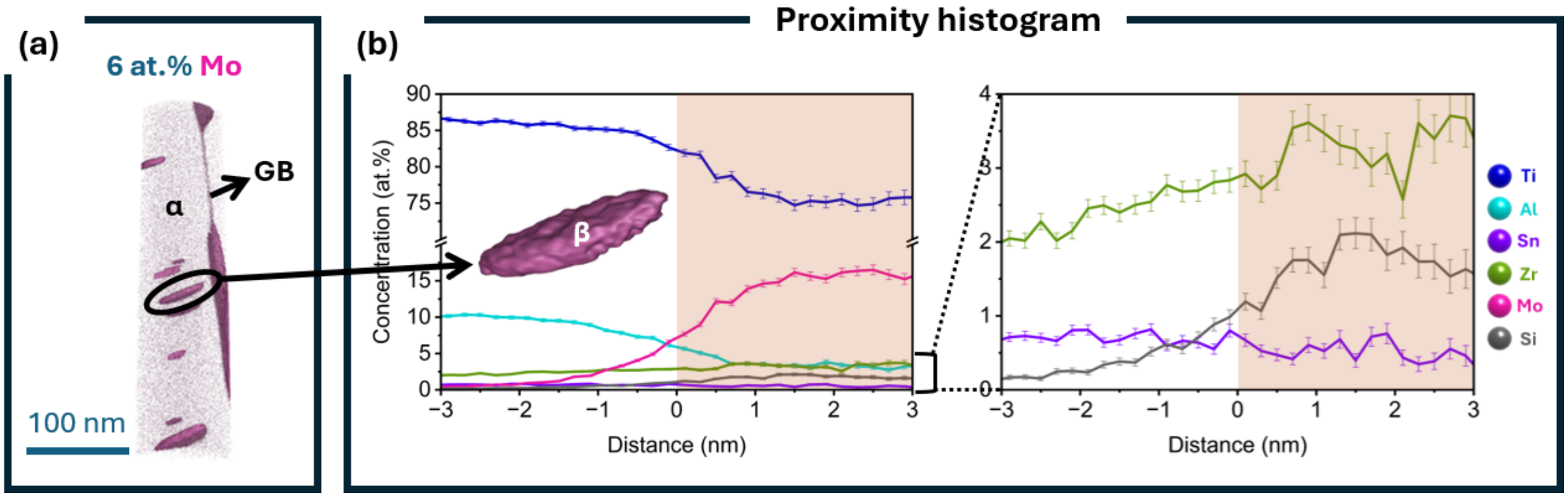

**Fig. 5.** (a) APT reconstruction of an aged sample showing several intragranular β precipitates arranged in a parallel array, with one precipitate magnified to show its oblate ellipsoidal morphology. (b) Corresponding proximity histogram from the magnified precipitate in (a).

Earlier works, however, have described the intragranular β precipitate morphology as plate-like, lath-like, or lenticular, partly because scanning electron microscopy (SEM) and TEM provide only two-dimensional projection images [31, 34, 35]. A flattened oblate ellipsoid can resemble each of these forms when viewed from different orientations. The present APT reconstructions provide three-dimensional (3D) evidence that the analysed intragranular β precipitates are better represented as an oblate ellipsoidal morphology. The dimensions of the intragranular β precipitates were expressed using three principal axes, where $a$ is the longest axis, $b$ is the intermediate axis, and $c$ is the minor axis corresponding to the thickness.

Fig. 6 shows a schematic drawing of the growth tendency of intragranular β precipitates based on the precipitate dimensions observed in the APT reconstruction. The drawing indicates that these precipitates develop toward highly elongated oblate ellipsoids, with a pronounced contrast between the lateral dimensions ($a$ and $b$ directions) and the thickness ($c$ direction). The measured axis ranges are tabled in the figure, with $a$ from 20 to 170 nm, $b$ from 12 to 45 nm and $c$ from 5 to 10 nm. The corresponding aspect ratios $c/a$ and $b/a$ are 0.06–0.25 and 0.26–0.60, respectively. These ratios confirm an oblate morphology because the length can be nearly an order of magnitude greater than the thickness. However, the precipitate dimensions should be regarded as apparent values, since local magnification effects caused by evaporation field differences between adjacent phases can distort precipitate size and morphology [36, 37].

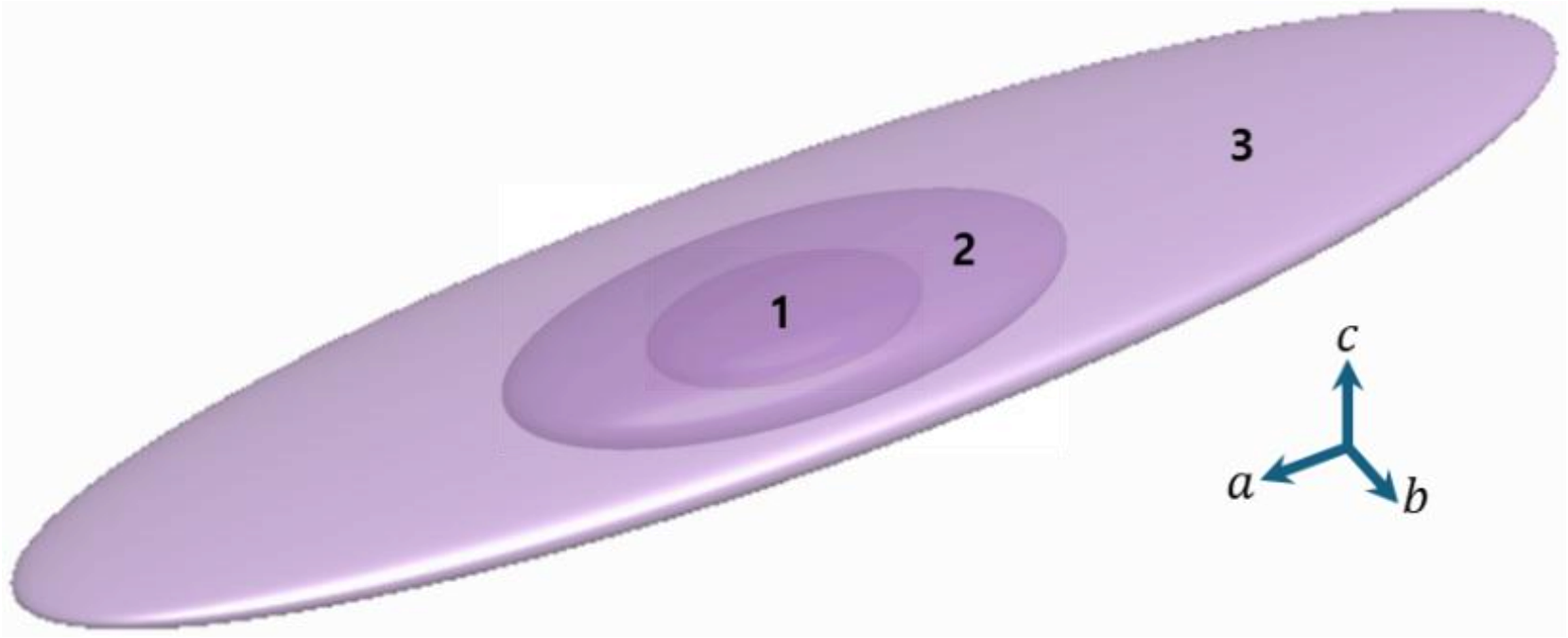

| | $a$ (nm) | $b$ (nm) | $c$ (nm) |
| --- | --- | --- | --- |
| **1** | 20 | 12 | 5 |
| **2** | 42 | 20 | 7.5 |
| **3** | 170 | 45 | 10 |

**Fig. 6.** Schematic representation of the growth tendency of the intragranular β precipitates based on observed dimensions in the APT reconstruction.

The fine acicular $α'$ produced by the high cooling rates of LPBF contains a high density of dislocations, twin boundaries and stacking faults, which can act as nucleation sites for intragranular β during ageing [38]. The range of observed dimensions may reflect staggered nucleation times, where precipitates that have nucleated earlier have longer growth windows and attain larger dimensions under diffusion-controlled growth [39]. Neighbouring precipitates can develop overlapping solute depletion fields (soft impingement) [40] and reduce the effective supersaturation and the concentration gradient that feeds growth. Later-forming precipitates arrest at smaller sizes once the local supply of β stabilisers (such as Mo) becomes reduced. The rate at which depletion fields expand is controlled by the solute diffusivity in α. First-principles calculations suggest that Mo is among the faster diffusers in dilute α-Ti at typical aging temperatures. This could accelerate the onset of soft impingement and amplify the size divergence [41].

### 3.2.3 Tensile properties

Fig. 7a and 7b show the three individual tensile curves obtained from repeat tests for LPBF Ti-6242S in the as-built and aged conditions. As shown in Table 2, the as-built condition exhibits a YS of 1230–1257 MPa, a UTS of 1431–1487 MPa, a total elongation of 5.0–5.2%, and a Young’s modulus of 110–119 GPa. The aged condition exhibits a YS of 1264–1285 MPa, which is slightly higher than that of the as-built condition. In contrast, the UTS decreases to 1349–1362 MPa after ageing. Young’s modulus also increases after ageing, from 110–119 GPa in the as-built condition to 118–122 GPa in the aged condition.

**Table 2.** Tensile results for each condition (as-built and aged). Three replicate results are given for yield strength (YS), ultimate tensile strength (UTS), elongation to fracture, and Young’s modulus.

| | | YS (MPa) | UTS (MPa) | Total Elongation (%) | Young’s Modulus (GPa) |
| --- | --- | --- | --- | --- | --- |
| As-built | 1 | 1237 | 1431 | 5.2 | 119 |
| | 2 | 1230 | 1463 | 5.0 | 113 |
| | 3 | 1257 | 1487 | 5.1 | 110 |
| Aged | 1 | 1285 | 1362 | 3.7 | 120 |
| | 2 | 1267 | 1349 | 4.3 | 122 |
| | 3 | 1264 | 1354 | 5.4 | 118 |

The total elongation in the aged condition ranges from 3.7 to 5.4% and exhibits a larger scatter than that in the as-built condition. The narrow YS and UTS ranges in the aged specimens suggest a comparable average resistance to plastic flow, which reflects a similar average precipitation strengthening [42, 43]. For non-spherical precipitates, the effective planar inter-particle spacing and mean planar precipitate diameter encountered by gliding dislocations vary with precipitate morphology and orientation relative to the slip plane. Since the dense intragranular $\beta$ precipitates observed in the aged condition have a high aspect ratio, the local slip resistance can depend on how the broad faces or long axes intersects the active slip planes in the $\alpha$ matrix [44]. The geometric effect is expected to vary locally, because the probability that a slip plane intersects an oblate precipitate depends on the angle between the slip plane and the precipitate habit plane or long-axis direction [44, 45]. When local slip transfer is unfavourable, blocked slip can lead to dislocation pile-up and local stress concentration, which can promote microcrack formation and crack propagation along slip bands in Ti-6242S [46, 47]. Thus, the larger elongation scatter in the aged condition is interpreted to reflect local deformation heterogeneity introduced by the dense intragranular $\beta$ precipitates.

The difference between UTS and YS provides a simple measure of the stress interval available for strain hardening after yielding [48]. This interval is about 219 MPa for the as-built condition and 83 MPa for the aged condition. The as-built material has a larger stress interval for post-yield strain hardening. Thus, the combination of a slightly higher YS and a lower UTS in the aged condition suggests that aging changes the post-yield strain hardening response. The aged condition resists the onset of plastic deformation slightly more, but has a smaller stress interval for additional strengthening before reaching the UTS than the as-built state.

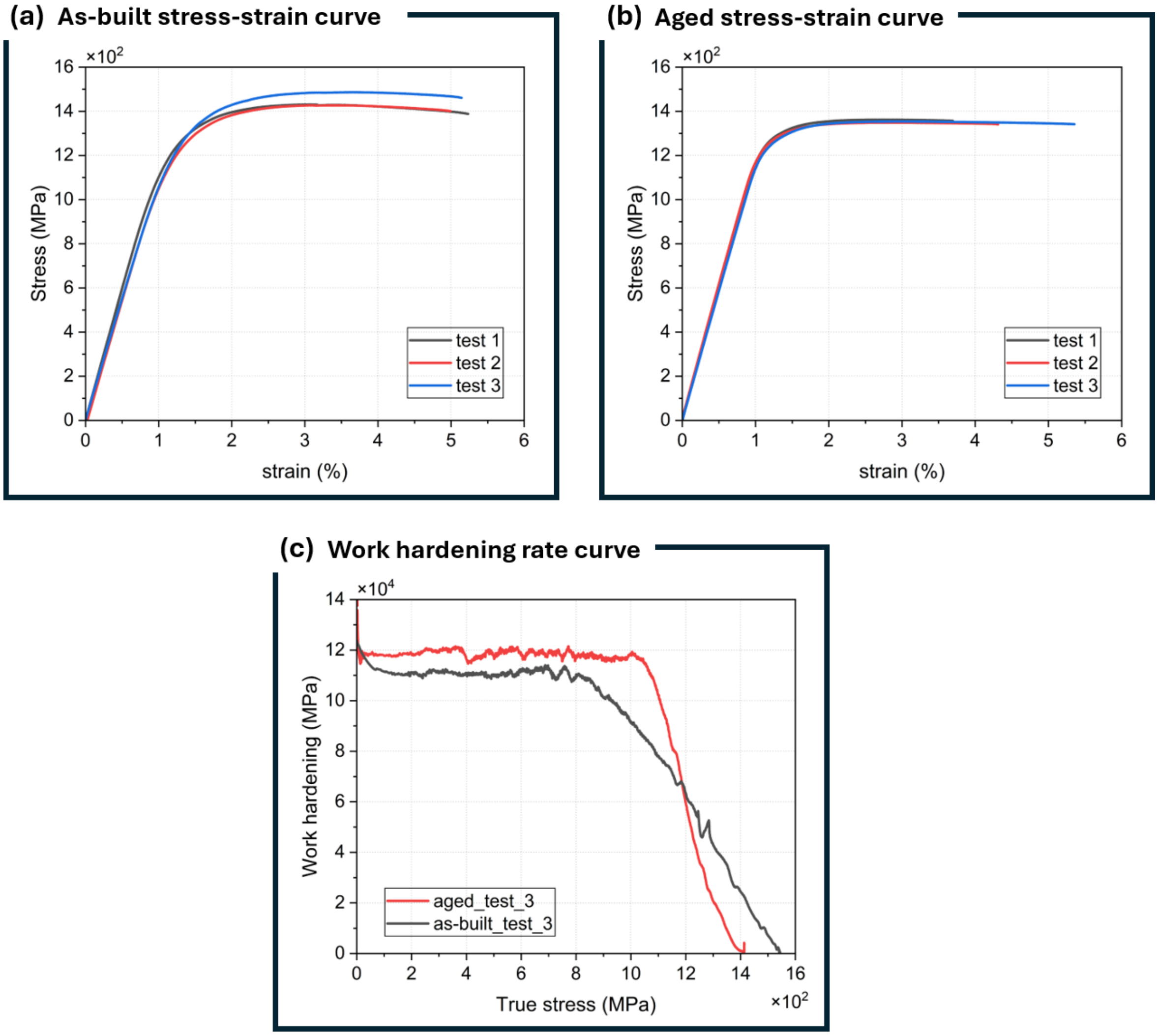

**Fig. 7.** Engineering stress-strain ($\sigma$ vs $\varepsilon$) curves for (a) the as-built and (b) the aged conditions, and (c) Kocks-Mecking work-hardening ($\theta = d\sigma/d\varepsilon$) curves ($\theta$ vs. true stress ($\sigma_{true}$)) for the as-built and aged conditions.

In Fig. 7c, the Kocks-Mecking plot presents the work hardening rate $\theta = d\sigma/d\varepsilon$ as a function of true stress ($\sigma_{true}$). Both conditions reveal an initial plateau region in $\theta$, and in this regime the aged condition maintains a slightly higher work hardening rate than the as-built condition. With increasing plastic strain, $\theta$ decreases from this plateau and the $\theta$-$\sigma_{true}$ curve moves towards the Considère criterion defined by $\theta = \sigma_{true}$, which marks the end of uniform elongation [49]. In the aged condition, $\theta$ falls more steeply with increasing $\sigma_{true}$, and the $\theta$-$\sigma_{true}$ curve reaches the Considère criterion sooner and at a lower $\sigma_{true}$ than in the as-built condition. Thus, the lower UTS of the aged condition indicates that, although the work hardening rate is higher, this advantage cannot be sustained over as large a stress increment beyond the yield point as the as-built condition.

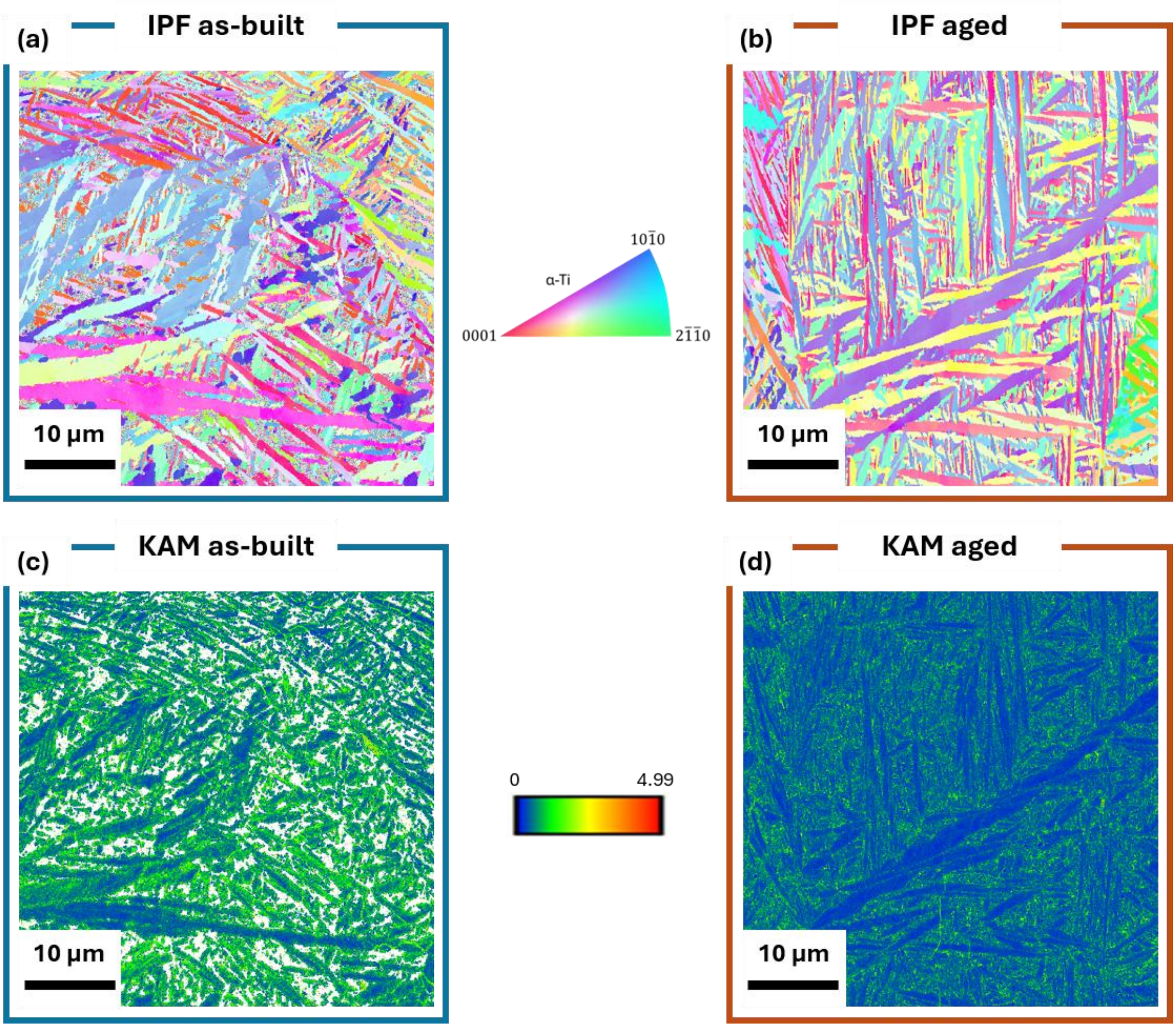

**Fig. 8.** EBSD maps and corresponding kernel average misorientation (KAM) maps from the hierarchical martensitic structure in the as-built ((a) and (c)) and aged ((b) and (d)) conditions. The EBSD maps share the inverse pole figure (IPF) colour legend, and the KAM maps share the heat map colour bar legend.

To relate this tensile behaviour to microstructural change, the EBSD orientation maps and the corresponding KAM maps for the as-built and aged conditions are compared in Fig. 8. In the as-built condition (Fig. 8a), the hierarchical $\alpha'$ lath network is dense. Numerous unindexed points occur in regions containing the finest lath substructure and closely spaced lath intersections. At the 40 nm step size, features finer than step size are under-sampled [50]. Overlapping diffraction signals from adjacent laths reduce pattern quality and hinder indexing at these locations [51]. The corresponding locations are shown in white in the KAM map. After ageing, Fig. 8b shows fewer unindexed points, and the corresponding white regions are largely absent from the KAM map in Fig. 8d. The remaining indexed regions generally show lower KAM values than those in the as-built map in Fig. 8c. KAM represents local misorientation, and the calculated values depend on the step size, kernel size, exclusion angle and measurement noise [52]. Under the same acquisition and processing conditions, the lower KAM values indicate reduced local misorientation, supporting partial recovery and suggesting a decrease in dislocation density during ageing [52, 53].

The finest higher-order $\alpha'$ lath substructure can be thermodynamically less stable because of its large interfacial area and high local curvature [54-56]. During ageing, reductions in interfacial energy and in the stored energy of the martensitic dislocation structure promote recovery of the martensitic structure and migration of fine $\alpha/\alpha$ interfaces [55-57]. As a result, the finest and most highly curved lath intersections and overlap regions are preferentially reduced, while the larger-scale primary to tertiary lath $\alpha$ network remains in the EBSD and BSE observations.

The precipitation of $\beta$ during maraging at $\alpha/\alpha$ GBs and within $\alpha$ grains represents one of the principal microstructural changes between the aged and as-built conditions. Decomposition of the higher order $\alpha'$ laths can reduce lath boundary density and weaken the strengthening contribution of the hierarchical martensitic structure. At the same time, the release of solute from the supersaturated $\alpha'$ matrix through segregation to $\alpha/\alpha$ GBs and partitioning into $\beta$ precipitates is expected to reduce the solid-solution strengthening contribution of the $\alpha$ matrix. However, the slight increase in YS suggests that precipitation strengthening from the high density of $\beta$ precipitates compensates for these softening contributions. Intragranular $\beta$ precipitates are particularly important for precipitation strengthening because they are embedded within the lath interiors. The dense parallel distribution can reduce the effective planar obstacle spacing on active slip planes and increase the number of $\alpha/\beta$ obstacles encountered by gliding dislocations [58-60]. The reduction in higher order $\alpha'$ lath boundary density increases the dislocation mean free path and reduces the geometrical storage rate during plastic deformation [61, 62]. Partial recovery separately lowers pre-existing dislocation density [63]. Although the intragranular β precipitates increase the initial resistance to plastic flow, the more rapid decline in $\theta$ shows that this strength increment is not accompanied by sustained dislocation hardening over a comparable post-yield stress interval [58, 62, 64].

## 3.3 Grain boundary analysis

### 3.3.1 Solute segregation

#### Segregation at α/β GBs

Across the APT datasets from the aged samples, the observed α/β GBs exhibited a consistent solute segregation tendency. A representative case is shown in Fig. 9a, where the corresponding 1D concentration profile was obtained from a cylindrical sub-volume normal to the α/β interface defined by the 6 at.% Mo isosurface. Ti and Al increase from 79.1 and 4.5 at.% in the β phase to 86.5 and 9.8 at.% in the α phase, respectively, while Mo and Si decrease from 11.9 and 1.8 at.% to below 0.2 and 0.1 at.% respectively.

#### Segregation at α/α GBs

Figs. 9c and 9d show a representative example of solute segregation at an α/α GB. Sn remains approximately constant across the GB, while Zr, Mo, and Si all show elevated concentrations at the boundary relative to the adjacent α matrix, reaching approximately 3.8, 2.5, and 0.9 at.%, respectively. Zr is about 9% larger in atomic radius than Ti. Zr segregation at the α/α GBs can be interpreted in terms of elastic interactions, since GB segregation of misfitting solute atoms has been described as driven by a reduction in lattice strain energy [65, 66]. Recent density functional theory (DFT) work shows that segregation energies scale with solute size and the volume change at GB sites [65].

Although Mo and Si are about 5.4% and 19.7% smaller than Ti, respectively, their segregation at the observed α/α GBs results from their limited solubility in α at 598 °C. At this aging temperature, Mo has limited solubility in the α phase [67], and Si dissolves more readily in the β phase than in the α phase [68]. Therefore, Mo and Si segregation at the α/α GB results from a low solubility sink effect [69]. In addition to this low solubility driving force, the co-segregation of Zr, Mo and Si at the α/α GB can be rationalised by solute-solute interactions, since pre-existing solute can modify the segregation energy states available to subsequent solutes [70, 71]. Twin boundary examples were also intercepted, as shown in Figs. 9e and 9f, but only minor segregation of Zr was observed while the other solutes remained at matrix levels.

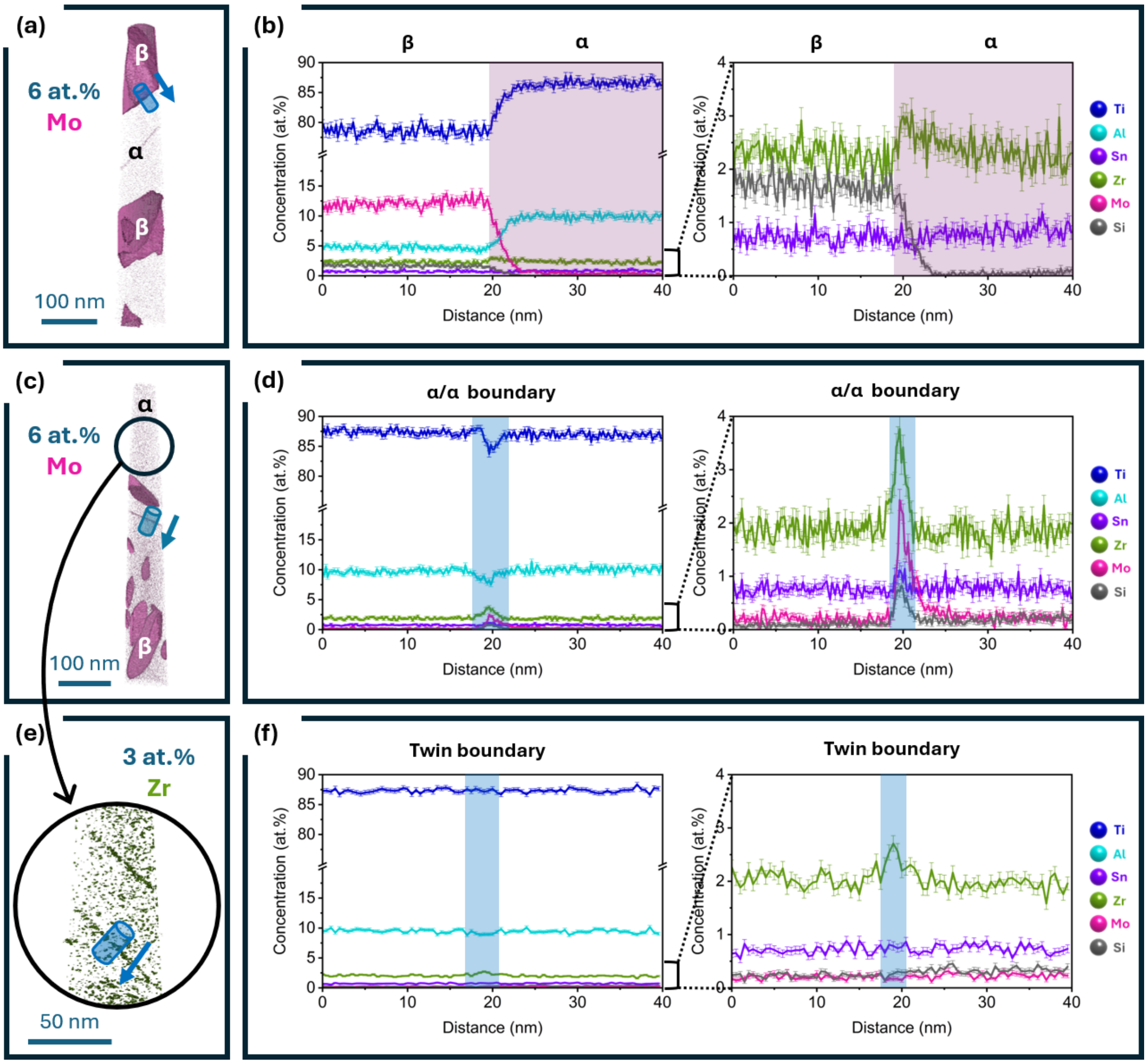

**Fig. 9.** APT reconstructions from the aged condition, with corresponding 1D composition profiles taken from the blue cylindrical sub-volumes indicated in each 3D map. Representative examples are given for (a) an α/β GB with its 1D composition profile in (b), (c) an α/α GB with its 1D composition profile in (d), and (e) a twin boundary with its 1D composition profile in (f).

### 3.3.2 α/α GB crystallography and chemistry

Figs. 10a and 10c present same-site correlation of APT with TEM-ACOM, to provide co-registered crystallographic and chemical information from samples in the aged condition. Image quality (IQ), phase, and IPF maps were derived from the electron diffraction patterns for each specimen. The corresponding APT reconstructions were spatially registered to these maps. Correlative comparison between the ACOM maps and APT reconstructions resolved three to four matched α/α GBs, which are labelled on the maps.

A slight residual misregistration is evident between the GB traces in the ACOM maps and those in the corresponding APT reconstructions. Phase identification can be affected when the α matrix and β precipitates are superimposed along the specimen thickness, because their Bragg reflections are contained in the same ACOM diffraction pattern and template matching selects the phase associated with the dominant diffracting signal [72]. Additionally, because specimen bending or tilting can alter the projection conditions and the resulting ACOM maps, the curved geometry of the APT specimen can produce local variations in specimen tilt relative to the electron beam [73].

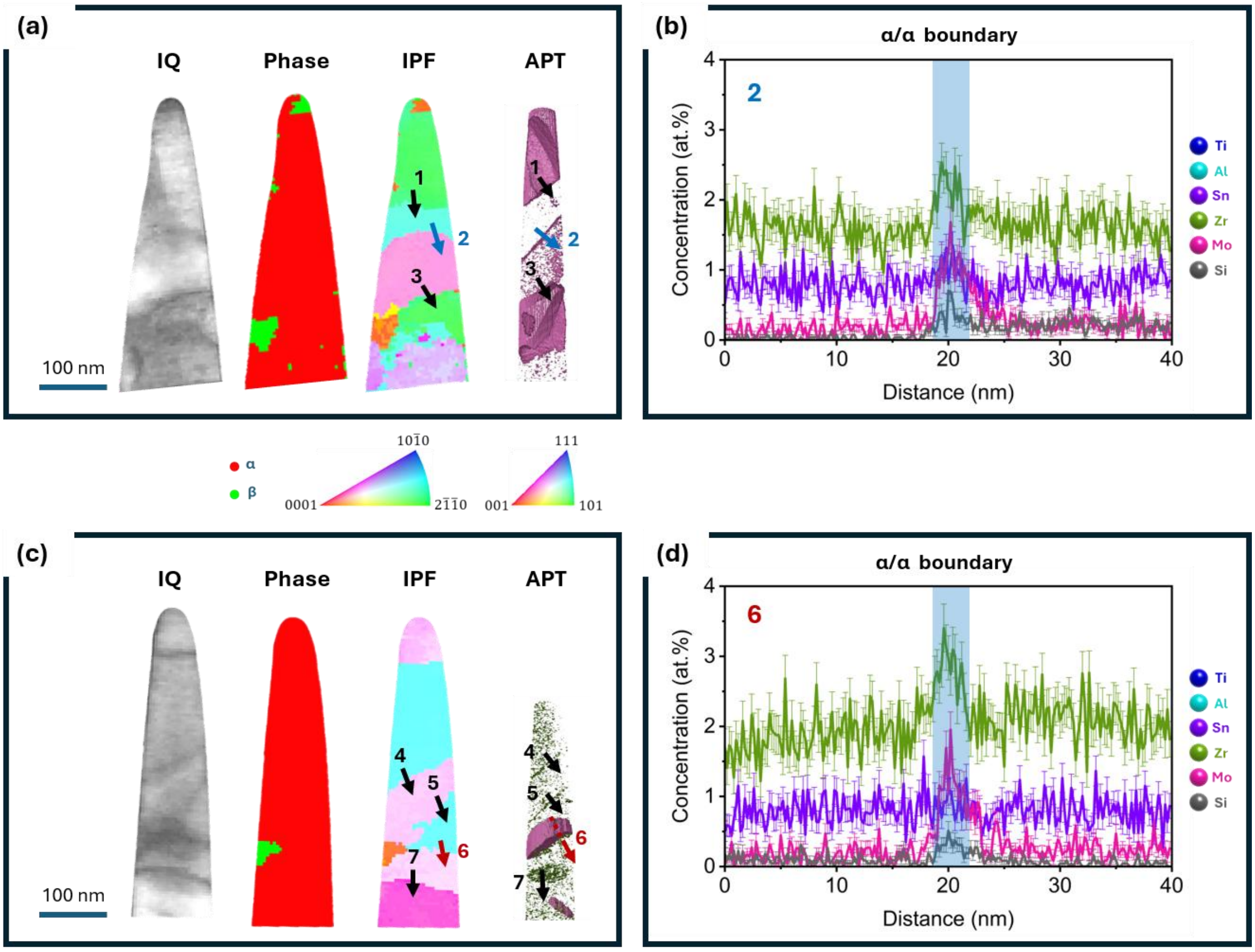

**Fig. 10.** Same-site correlation of APT with TEM-ACOM for aged samples. ACOM results include image quality (IQ), phase, and orientation maps, where the orientation maps use IPF colour legends specific to the α (hexagonal close-packed) and β (body-centred cubic) phase in Ti. 1D composition profiles correspond to the numbered interfaces labelled on the APT maps in blue and red.

Precession electron diffraction (PED) reduces some of these effects but does not remove them completely. When pattern quality decreases, the difficulty of identifying crystal phases from correlation scores alone becomes significant for phases with similar diffraction patterns. In the present α+β microstructure, the β precipitates appeared smaller in the automated phase map than in the corresponding APT reconstruction. In addition, phase pattern similarity near the BOR introduces pseudosymmetry. When two candidate phases produce diffraction patterns that are intrinsically similar, template matching can correctly recover orientation but struggles to discriminate phase [74, 75].

Figs. 10b and 10d present 1D composition profiles obtained from cylindrical sub-volumes placed across GB-2 and GB-6, respectively. Relative to the adjacent α matrix, both boundaries show clear segregation of Mo and Si at the interface, whereas Zr shows a weaker increase ranging from a slight elevation above the α matrix baseline to a distinct interfacial peak. In the same-site TEM-ACOM/APT analysis, the crystallographic character resolved by ACOM was directly compared with the local solute distribution measured by APT at the same α/α GBs. The combined analysis was used to examine whether segregation behaviour was related to GB misorientation and whether GB crystallography and solute segregation could be associated with the limited ductility.

In titanium alloys the β to α phase transformation is described by the BOR and can generate twelve crystallographic α variants per parent β grain. These variants organise into six geometrical pairs that commonly form α/α interfaces. Neighbouring α variants display a restricted set of intervariant misorientations, with dominant angle-axis types at 10.5°, 60°, 63.26° and 90°, as widely reported in EBSD-based statistics and variant selection studies [76-78]. Analysis of the present ACOM measurements reveals that the misorientation angles cluster between 63.34° and 64.84° (Table 3) and are understood to correspond to the 63.26° α/α variant relationship ($[\overline{10}\ 5\ 5\ \overline{3}]$ rotation axis).

Minor departures from the exact BOR are expected under process-dependent constraints such as cooling history [79], and stress relaxation during FIB thinning can cause atomic plane bending and local crystal rotation in APT specimens [80, 81]. Thus, the α/α misorientation angle is distributed over a range of values. In addition, measurements taken immediately adjacent to a boundary draw on a mixed diffraction volume from both grains, which can degrade orientation precision and bias the observed misorientation upwards [51]. The range of 63.34°–64.84° observed in the present ACOM measurements can be explained by these factors.

As reported in Table 2, the tensile elongation of LPBF Ti-6242S is about 5%, less than half that reported for some conventionally processed conditions [82, 83]. LPBF processing-induced defects can influence ductility [18], but fracture-surface analysis and defect-controlled crack initiation are not examined in detail in the present study. The present results instead focus on three microstructural factors that may contribute to the limited elongation. First, as discussed above, the more rapid decrease in the work hardening rate in the aged condition shown in Fig. 7c indicates a reduced capacity to sustain strain hardening during the later stages of plastic deformation [49, 84]. Secondly, the segregation of Zr, Mo and Si measured at the analysed α/α GBs can affect the ease of dislocation passage [85]. If this segregation has an embrittling effect, the ability to relieve local stress concentrations may be impaired, which could contribute to the limited elongation [86]. Thirdly, as discussed below, the observed α/α GBs have crystallographic geometries that are unfavourable for slip transfer.

**Table 3.** Misorientation angles corresponding to the numbered GB interfaces in Fig. 10, compared with known intervariant angles. Luster-Morris parameter ($m'$) values were computed for the representative hexagonal close-packed (hcp) slip systems.

| | | **Fig. 10a** | | | **Fig. 10c** | | | |
|---|---|---|---|---|---|---|---|---|
| | | **1** | **2** | **3** | **4** | **5** | **6** | **7** |
| **Rotation angle (calculated)** | | 1.90° | 64.49° | 64.45° | 57.79° | 56.43° | 64.84° | 63.34° |
| **Rotation angle (ideal)** | | - | 63.26° | 63.26° | 57.42° | 57.42° | 63.26° | 63.26° |
| **Rotation axis** | | - | $[\overline{10}\ 5\ 5\ \overline{3}]$ | $[\overline{10}\ 5\ 5\ \overline{3}]$ | $[1\ 0\ \overline{1}\ 1]$ | $[1\ 0\ \overline{1}\ 1]$ | $[\overline{10}\ 5\ 5\ \overline{3}]$ | $[\overline{10}\ 5\ 5\ \overline{3}]$ |
| **$m'$** | **Basal** $\{0001\}\langle a \rangle$ | 0.99 | 0.47 | 0.48 | 0.53 | 0.55 | 0.45 | 0.48 |
| | **Prismatic** $\{10\overline{1}0\}\langle a \rangle$ | 0.98 | 0.46 | 0.53 | 0.58 | 0.59 | 0.45 | 0.47 |

Euler angles extracted from the ACOM raw data were used to compute the Luster-Morris parameter ($m'$) [87] for representative HCP slip systems (basal and prismatic), and the results are listed in Table 3. The parameter is defined as $m' = \cos\varphi \cdot \cos\kappa$, where $\varphi$ is the angle between the slip plane normals and $\kappa$ is the angle between the slip directions in the two adjoining α variants. It ranges from 0 to 1 and provides a geometric measure of slip system alignment across a GB. Values close to unity correspond to high geometric compatibility, where the slip planes and slip directions in adjacent grains are nearly parallel and slip can be transmitted more readily across the boundary. In contrast, low $m'$ values indicate poor alignment of the slip planes and/or slip directions, so slip transfer becomes less favourable and the boundary is more likely to act as a barrier to slip transmission. Room temperature deformation is dominated by $\langle a \rangle$ slip on prismatic and basal systems [88], so the present analysis focused on these slip systems. A previous study reported that slip transfer was observed for $m'$ values down to approximately 0.64 [89]. The calculated $m'$ values for the analysed 63.26° α/α GBs were below this threshold and indicate that slip transfer between neighbouring α grains is geometrically unfavourable.

Fig. 11a and b present the solute-excess analysis of GBs 2 and 6, the two 63.26° α/α GBs identified in the 1D composition profiles shown in Figs. 10b and 10d. The profiles were fitted using a model consisting of a constant matrix concentration and a Gaussian function centred at the interface. The resulting curves were used to compare the segregation profiles and integrated excess fraction of solutes at each GB. For Zr, Mo and Si, the Gaussian segregation peak above the constant matrix concentration was integrated separately over symmetric intervals centred on the fitted peak position of each solute. The same integration width was applied to all three solutes and progressively increased about their respective peak centres. The curve reached a plateau when the integration range extended into the α matrix region, which showed that the segregation peak had been integrated and that the plateau value represented the total excess fraction of each solute.

At GB 2, Mo exhibited the highest interfacial excess, followed by Si and Zr, whereas at GB 6, Zr and Mo exhibited comparable interfacial excesses that were both higher than that of Si. The excesses of Zr, Mo and Si were summed at each integration width to obtain the total solute excess for each GB, as shown in Fig. 11c. Although the element-resolved excesses differ between the two boundaries, their summed values approach comparable plateau levels. However, the curves reach these plateau values over different integration widths. The broader fitted segregation profiles at GB 2 and the larger integration width required to include the full excess suggest that GB 2 has a larger chemical width than GB 6. In addition, the fitted peak positions of Zr, Mo and Si do not coincide along the 1D composition profiles. Since the local core structure and strain state vary across the boundary [90], the segregation tendency of individual GB sites depends on their local atomic environment, including atomic volume and coordination [91]. GB inclination, faceting and local atomic motifs also affect the spatial distribution of solute atoms and the ability of GBs to accommodate them [92]. Therefore, Zr, Mo and Si can occupy different energetically favourable segregation sites [93]. The different solute segregation behaviours observed at the two GBs with the same misorientation indicate that a direct correspondence between misorientation angle and solute segregation is difficult to establish.

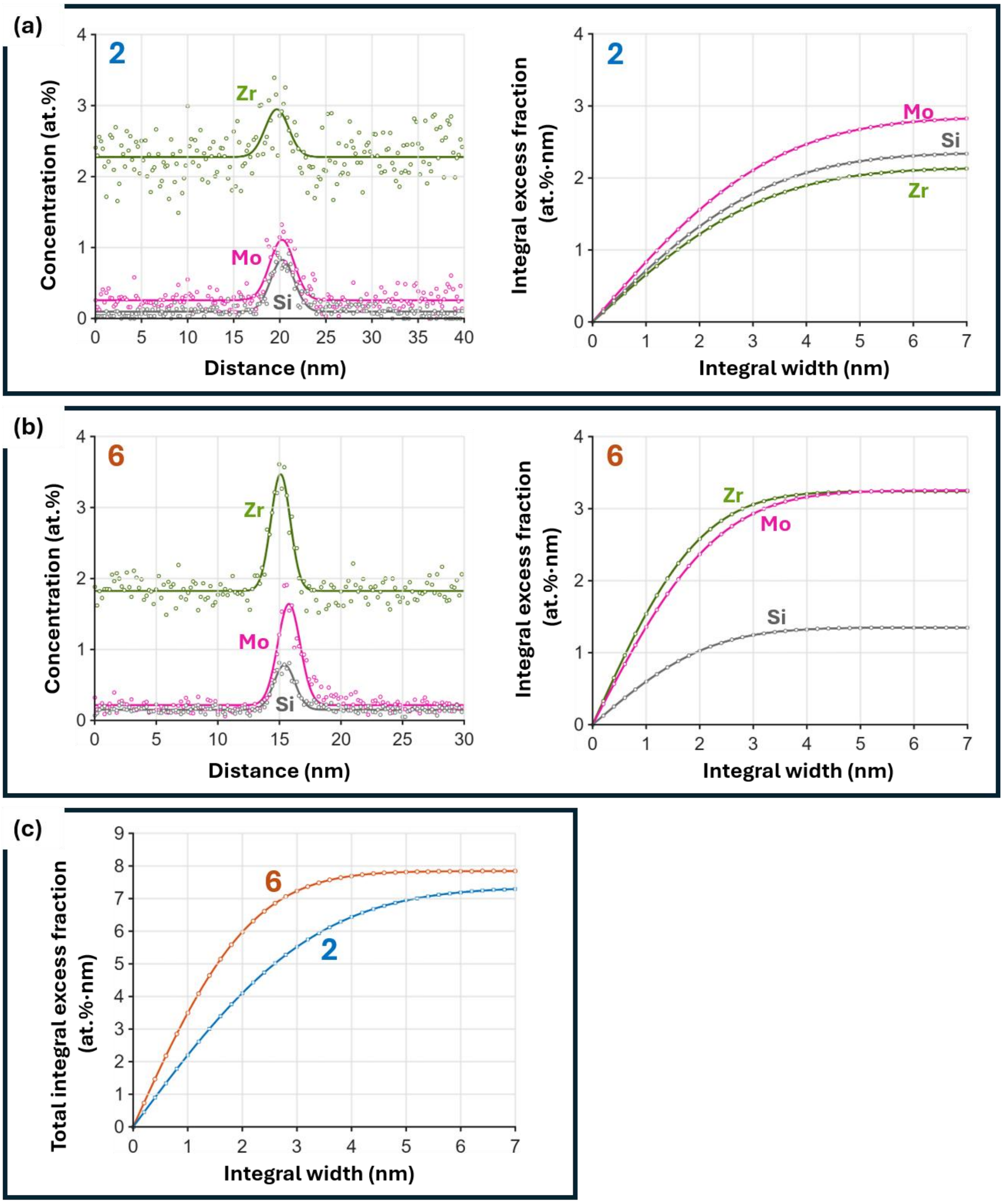

**Fig. 11.** Quantification of solute excess at two 63.26° $\alpha/\alpha$ GBs. (a,b) 1D Zr, Mo and Si concentration profiles measured across the selected $\alpha/\alpha$ GBs, together with Gaussian fits. The background-corrected Gaussian contributions were integrated separately for each solute to obtain the element-resolved interfacial excess as a function of integration width (GB width). (c) Total solute excess, obtained by summing the Zr, Mo and Si excess values, plotted as a function of GB width.

# 4. Conclusions

In this study, LPBF-fabricated Ti-6242S was subjected to a maraging treatment at 598 °C for 8 h, and the resulting changes in microstructure, tensile properties and local chemistry were compared with the as-built condition. Additionally, a direct correlative microscopy approach combining TEM-ACOM and APT was applied to obtain misorientation and local chemical information from the same α/α grain boundaries. The conclusions are as follows:

1. The as-built condition consisted of a hierarchical, basket-weave arrangement of martensitic laths. APT revealed Sn, Zr, Mo and Si enrichment at the $\alpha'$ lath boundaries, indicating that short-range solute redistribution occurred as a result of the intrinsic heat treatment effect caused by repeated layer-wise thermal cycling during LPBF processing. Furthermore, a Mo-enriched β embryo, consistent with an early stage β precipitate, was observed near an $\alpha'$ lath boundary, highlighting the extent of local structural evolution that had already occurred prior to ageing.

2. Maraging produced a multi-modal β precipitation landscape, including β precipitates along α/α GBs, coalesced β precipitates at lath junctions and intragranular β precipitates within α laths. The intragranular β precipitates exhibited an oblate ellipsoidal morphology, developed a high aspect ratio during growth, and formed local parallel arrays with a shared habit plane orientation and elongation direction.

3. Compared with the as-built condition, the aged condition showed a slight increase in YS and Young’s modulus, but a reduction in UTS. Kocks–Mecking analysis showed that the aged condition maintained a slightly higher work hardening rate but reached the Considère criterion sooner and at a lower true stress. Although maraging introduces strengthening via intragranular β precipitation, this is counterbalanced by concurrent weakening caused by:

   i. the reduced density of higher order $\alpha'$ lath boundaries,

   ii. partial recovery and reduction in dislocation density,

   iii. reduced solid solution strengthening of the $\alpha'$ due to solute redistribution.

Consequently, maraging shortened the period of sustained dislocation hardening over the post-yield stress interval. In addition, the aged condition showed greater scatter in total elongation, which is interpreted as a reflection of local deformation heterogeneity introduced by the dense distribution of high aspect ratio intragranular β precipitates.

4. The predominant 63.26° α/α GB misorientation is considered to contribute to the limited ductility, where the Luster–Morris parameters for basal and prismatic $\langle a \rangle$ slip indicated that slip transfer is geometrically unfavourable. Two α/α GBs with the same 63.26° misorientation showed comparable total solute excesses, but different element-resolved interfacial-excess trends for Zr, Mo and Si and different integration widths required for the total solute excess to reach saturation. Thus, a direct correspondence between misorientation angle and segregation behaviour was difficult to establish.

# Data availability

Data will be made available on request.

# CRediT authorship contribution statement

**Joonhwan Kim:** Conceptualization, Methodology, Investigation, Data curation, Visualization, Writing – original draft, review & editing. **Shenglu Lu:** Writing – review & editing, Resources. **Yoonhee Lee**: Writing – review & editing, Formal analysis. **Milan Brandt:** Writing – review & editing, Resources, Funding acquisition. **Ma Qian:** Writing – review & editing, Resources, Funding acquisition. **Peter D. Hodgson:** Conceptualization, Writing – review & editing, Resources, Funding acquisition, Supervision, Project Administration. **Ross K.W. Marceau:** Conceptualization, Methodology, Resources, Writing – review & editing, Supervision, Project Administration.

# Declaration of competing interest

The author Ross K.W. Marceau is Deputy Coordinating Editor and a Technical Editor for Acta Materialia and was not involved in the editorial review or the decision to publish this article. To avoid a conflict of interest, Ross K.W. Marceau was blinded to the record and another editor processed this manuscript.

# Acknowledgements

This project was supported by the Australian Research Council (ARC) through DP220103407. The authors acknowledge the instruments, technical and scientific assistance of Deakin University's Advanced Characterisation Facility, a Linked Laboratory of Microscopy Australia, particularly the support from Drs. Adam Taylor, Pavel Cizek and Hossein Beladi.